\documentclass[11pt]{article}

\usepackage[a4paper,margin=1in]{geometry}
\usepackage{amsmath,amssymb,amsthm}
\usepackage{array,booktabs}
\usepackage{authblk}
\usepackage{graphicx}
\usepackage{microtype}
\microtypesetup{expansion=false}
\usepackage{xcolor}
\usepackage{tikz}
\usetikzlibrary{positioning,fit,backgrounds}
\usepackage[numbers,sort&compress]{natbib}
\usepackage[hidelinks]{hyperref}
\usepackage[nameinlink,noabbrev]{cleveref}

\newtheorem{lemma}{Lemma}
\newtheorem{proposition}{Proposition}
\newtheorem{theorem}{Theorem}

\newcounter{algorithm}
\newenvironment{algorithmblock}[1]{%
  \refstepcounter{algorithm}%
  \par\medskip\noindent\hrule\nobreak\smallskip\nobreak
  \noindent\textbf{Algorithm~\thealgorithm. #1}\par\nobreak\smallskip\nobreak
  \noindent\begin{minipage}{\linewidth}\small
}{%
  \end{minipage}\par\smallskip\hrule\medskip
}

\newcommand{\Oh}{\mathcal{O}}
\newcommand{\Cuts}{\mathcal{K}}
\newcommand{\AP}{\operatorname{AP}}
\newcommand{\bnd}{\operatorname{bd}}

\pdfmapfile{=cm.map}
\pdfmapfile{+cmextra.map}
\pdfmapfile{+symbols.map}

\title{Articulation-Based and Hybrid Algorithms for Enumerating Minimal
$s$--$t$ Cuts in Undirected Networks}

\author[1]{Majid Forghani-elahabad}
\author[2]{Mohammad K. Fallah}
\author[3]{Min Xie}
\affil[1]{Center of Mathematics, Computing, and Cognition, Federal University
of ABC, Santo Andr\'e, SP, Brazil}
\affil[2]{Shahrood University of Technology, Shahrood, Semnan, Iran}
\affil[3]{Department of Systems Engineering, City University of Hong Kong,
Hong Kong}
\date{}

\begin{document}

\maketitle

\begin{abstract}
When several links in a network fail, a minimum cut gives the smallest
number of failures that can disconnect two terminals. It does not tell us
which other combinations also cause disconnection or whether two protection
options with the same minimum cut size leave different numbers of outage
scenarios. The family of minimal cuts answers these questions, but it can
be exponentially large. We propose two algorithms to enumerate all minimal
cuts between a source and a sink in an undirected network. The articulation-based
algorithm (ABA) classifies the candidate vertices of the current sink shore
in one depth-first search. The Hybrid algorithm instead tests the candidates
individually when the candidate set is small. Both algorithms use the same
branching rule to enumerate each cut once. We establish their correctness
and time complexity and calibrate the Hybrid threshold separately from the
final comparison. On 192 random instances, ABA and Hybrid-2 achieved
geometric-mean speedups of 1.128 and 1.145 over the 2020 algorithm. The
corresponding speedups on the 30 SNDlib instances completed by all three
methods were 1.897 and 1.911. Both proposed methods also completed the six
remaining SNDlib instances, for which the 2020 algorithm reached the two-hour
limit. In a case study on the SNDlib GEANT topology, three single-link
protection options increased the minimum cut size from five to six, but
left between eight and sixteen distinct six-link outages that disconnect
the selected terminal pair.
\end{abstract}


\medskip
\noindent\textit{Corresponding author:} Majid Forghani-elahabad
(\texttt{m.forghani@ufabc.edu.br}).

\section{Introduction}
\label{sec:introduction}

Suppose two sites in a communication network must remain connected when
several links are out of service. Knowing the smallest number of failures
that can separate them is useful, but it does not necessarily tell an
engineer which link to protect. Two choices may both eliminate every
smallest cut, yet leave very different combinations of failures that
disconnect the sites. The inclusion-minimal cuts describe these combinations
without listing all their supersets. They provide a basis for comparing
protection options and for defining failure events in a reliability model
\citep{forghani2019mcapprox,li2026enhancing}.

Connectivity is also a starting point in models of power supply,
distribution, and manufacturing networks
\citep{almuhaini2013power,niu2017distribution,niu2024logistics,yeh2023hybridflow}.
In a binary-state network, minimal cuts and minimal paths describe the
minimal failure and success events, respectively. Under a specified model
of link failures, the probability of disconnection is the probability of the
union of the cut events; decision diagrams are one way to
represent the corresponding logic~\citep{marichal2016structure,xing2025decision}.
In multistate models, minimal cuts can serve as a starting point for
generating upper boundary vectors ($d$-MCs) for a prescribed flow demand
\citep{forghani2014multistate,forghani2016upper,niu2017dmc,yeh2008fast,
hao2019multistate,niu2020solution,forghani2021chapter}. Recent studies have
considered heterogeneous component states, the elimination of duplicate
candidates, and the generation of boundary vectors for multiple demand
levels~\citep{zhang2025heterogeneous,xu2026improved,niu2026subtraction}.
Complementary approaches use lower boundary vectors ($d$-MPs), including in
models with delivery-time or transmission-cost constraints
\citep{forghani2017lower,forghani2019mpapprox,forghani2022flow,
kozyra2024parallel,forghani2023using,forghani2026cost}. The present work
addresses the underlying edge-cut enumeration problem, not the subsequent
calculation of capacities, flow, or probabilities.

Let $G=(V,E)$ be a connected undirected graph with source vertex $s$ and sink
vertex $t$. An $s$--$t$ cut is a set of edges whose removal disconnects $s$ from
$t$. It is minimal if none of its proper subsets is still an $s$--$t$ cut.
Thus, minimality is with respect to set inclusion and is different from
minimum cardinality. The problem studied here is to enumerate all minimal
$s$--$t$ cuts.

Several algorithms have been developed for this enumeration problem and its
variants. Early methods addressed a specified vertex pair in an undirected
graph, including implicit enumeration procedures and blocking rules that
generate every minimal cut once~\citep{arunkumar1979enumeration,
abel1982determination}. Tsukiyama et al. gave an algorithm for enumerating
all graph cutsets with linear time per output, and Provan and Shier later
presented a general framework for listing several classes of cuts in directed
and undirected graphs~\citep{tsukiyama1980enumerate,provan1996paradigm}.
More recently, Raffaele et al.\ \citep{raffaele2024bonds} gave a
$\widetilde{\Oh}(n)$-delay algorithm for listing all bonds of an
undirected graph, without fixing a terminal pair. Another approach, used in
the Fast-MCS tool \citep{janardhanan2026fastmcs}, derives cutsets from
minimal path sets. Here we work directly on the graph for a fixed pair,
without generating the paths first. Yeh~\citep{yeh2006allmc} likewise
works directly on the graph, using a vertex-set representation of the
cuts for a specified pair and extending the procedure to all pairs.

The number of minimal cuts can be exponential in the size of the network.
Moreover, several related counting and exact reliability problems are
\#P-complete~\citep{provan1983complexity}. These facts do not rule out efficient
output-sensitive enumeration, but they make it important to avoid work that
does not contribute to a new cut. The present study is motivated by this
implementation-level question: how can the feasible branches of the search
be identified with fewer repeated connectivity computations?

In \citet{forghani2020allmc}, an improved candidate-by-candidate algorithm
was proposed after addressing difficulties in two earlier procedures. The
algorithm maintains a current cut incrementally and tests whether each
candidate vertex can be moved to the source shore. We refer to it as the
\emph{2020 algorithm} below. At each search state, the feasibility test
removes one candidate vertex from the current sink-side subgraph and checks
whether the remaining subgraph is connected to $t$. The test is repeated for
the candidate vertices, even though the resulting subgraphs differ by only
one vertex.

Earlier enumeration methods already achieve linear time per cut. Here the
aim is to reduce repeated connectivity work within a canonical shore search, rather than to improve
the linear-per-cut order. We measure the effect by comparing the new test
with the candidate-by-candidate procedure. One can sort the cuts after
generation to remove duplicates \citep{yeh2024efficient}; our branching rule
instead assigns a cut to only one branch.

The tests for different candidates can share the same search of the sink
shore. A vertex in a connected graph is an \emph{articulation vertex} if its
removal increases the number of connected components. Hence, removing
a non-articulation vertex preserves the connectivity of the remaining graph;
the articulation vertices of a graph can be identified by one depth-first
search in linear time~\citep{tarjan1972dfs}. Applied to the sink-side
subgraph, this gives a simultaneous feasibility test for the candidate
vertices and leads to the articulation-based algorithm (ABA).

Using one articulation-point search is not always preferable when the
candidate set is very small. To address this, we propose a Hybrid algorithm.
It retains the same search tree and changes only the feasibility test: it
uses individual connectivity tests for a small candidate set and the
articulation-based classification otherwise. The switching threshold is
selected in a separate calibration experiment, before the final algorithm
comparison. The two proposed procedures thus differ in the implementation of
the feasibility test, not in the cuts that they generate.

The contributions of this work are as follows. First, we present a
simultaneous feasibility test that identifies the admissible candidates by
one articulation-point computation. Second, we develop the canonical ABA
and prove that it enumerates every minimal $s$--$t$ cut exactly once. Third,
we introduce the Hybrid algorithm and establish that its change of
feasibility test preserves the same enumeration. Finally, we compare the
2020 algorithm, ABA, and Hybrid on four classes of random networks and on
selected SNDlib telecommunication topologies~\citep{orlowski2010sndlib}.
For one of these topologies, we use the enumerated cuts to compare
single-link protection options. This example shows what the full cut
family can tell us beyond the minimum cut size.

The remainder of the paper is organized as follows. Section~\ref{sec:prelim}
gives the notation and preliminary results. Section~\ref{sec:algorithms}
briefly recalls the 2020 algorithm and presents ABA and Hybrid. Their
correctness and complexity are established in Section~\ref{sec:correctness}.
Section~\ref{sec:experiments} reports the computational experiments, and
Section~\ref{sec:conclusion} gives the concluding remarks.

\section{Preliminaries and notation}
\label{sec:prelim}

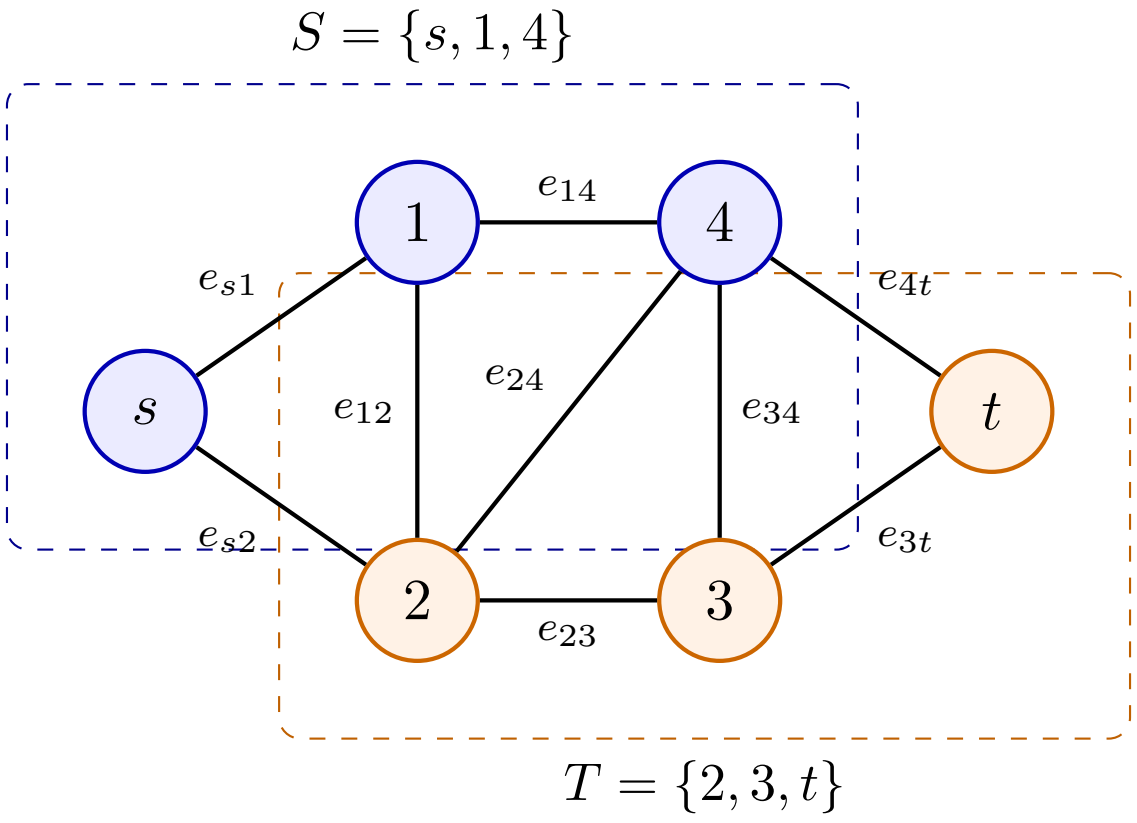
\begin{figure}[t]
\centering
\begin{tikzpicture}[
  vertex/.style={circle,draw,thick,minimum size=8mm,inner sep=0pt},
  terminal/.style={circle,draw,very thick,minimum size=8mm,inner sep=0pt},
  source/.style={circle,draw=blue!70!black,fill=blue!8,thick,minimum size=8mm,inner sep=0pt},
  sinkside/.style={circle,draw=orange!80!black,fill=orange!10,thick,minimum size=8mm,inner sep=0pt},
  edge/.style={draw,thick}
]
\node[source]   (s) at (0,0) {$s$};
\node[source]   (1) at (1.8,1.25) {$1$};
\node[sinkside] (2) at (1.8,-1.25) {$2$};
\node[source]   (4) at (3.8,1.25) {$4$};
\node[sinkside] (3) at (3.8,-1.25) {$3$};
\node[sinkside] (t) at (5.6,0) {$t$};

\draw[edge] (s)--node[above left] {\scriptsize $e_{s1}$}(1);
\draw[edge] (s)--node[below left] {\scriptsize $e_{s2}$}(2);
\draw[edge] (1)--node[left] {\scriptsize $e_{12}$}(2);
\draw[edge] (1)--node[above] {\scriptsize $e_{14}$}(4);
\draw[edge] (2)--node[below] {\scriptsize $e_{23}$}(3);
\draw[edge] (2)--node[above left] {\scriptsize $e_{24}$}(4);
\draw[edge] (3)--node[right] {\scriptsize $e_{34}$}(4);
\draw[edge] (3)--node[below right] {\scriptsize $e_{3t}$}(t);
\draw[edge] (4)--node[above right] {\scriptsize $e_{4t}$}(t);

\begin{scope}[on background layer]
\node[fit=(s)(1)(4),draw=blue!55!black,dashed,rounded corners,
      inner sep=5mm,label=above:{\small $S=\{s,1,4\}$}] {};
\node[fit=(2)(3)(t),draw=orange!75!black,dashed,rounded corners,
      inner sep=5mm,label=below:{\small $T=\{2,3,t\}$}] {};
\end{scope}
\end{tikzpicture}
\caption{A small benchmark network illustrating the shores $S$ and $T$.
The five edges crossing the dashed regions constitute $\delta(S)$.}
\label{fig:benchmark}
\end{figure}

Let $G=(V,E)$ denote the input graph, with source $s$ and sink $t$.
We write $n=|V|$ and $m=|E|$. To illustrate the notation, we use the
network in Fig.~\ref{fig:benchmark}, which has $n=6$ and $m=9$.

For two vertex sets $U,W\subseteq V$, let
\[
 E(U,W)=\{uv\in E:u\in U,\ v\in W\}.
\]
If $U=W$, we simply write $E(U)=E(U,U)$. The subgraph induced by
$U$ is $G[U]=(U,E(U))$. Moreover,
\[
 \overline U=V\setminus U,\qquad \delta(U)=E(U,\overline U).
\]
The two sets $U$ and $\overline U$ are called the shores of the cut
$\delta(U)$. When $s\in U$ and $t\notin U$, they are respectively the
source shore and the sink shore.

For example, let $S=\{s,1,4\}$ and $T=V\setminus S=\{2,3,t\}$.
Then $E(T)=\{e_{23},e_{3t}\}$, so $G[T]$ is the path $2$--$3$--$t$.
The current cut is
\[
 C=\delta(S)=E(S,T)=\{e_{s2},e_{12},e_{24},e_{34},e_{4t}\}.
\]
We store $C$ as part of the search state, although it is determined by $S$.

The search maintains connected shores $S$ and $T=V\setminus S$, with
$s\in S$ and $t\in T$. The vertices of the sink shore adjacent to the source
shore form the boundary
\begin{equation}
 \bnd(S,T)=\{v\in T:E(\{v\},S)\ne\varnothing\}.
 \label{eq:boundary}
\end{equation}
A vertex $v\in T\setminus\{t\}$ can be transferred to $S$ while preserving
the connectivity of both shores if and only if it is on this boundary and is
not an articulation vertex of $G[T]$. Accordingly, writing
$\AP(T)=\AP(G[T])$, we have the next result.

In the example, $\bnd(S,T)=\{2,3\}$ and $\AP(T)=\{3\}$.
For a search state $X=(S,T,C,F)$, the forbidden set $F$ records vertices
excluded by canonical branching, which uses a fixed vertex order $\prec$.
If $F=\{2\}$, the candidate set is $U(X)=\{3\}$. Node 3 is an
articulation vertex, so neither ABA nor Hybrid can extend this state:
$Q(X)=Q_\theta(X)=\varnothing$ for any switching threshold $\theta$.

We write $\Cuts$ for the family of reported cuts and $\sigma=|\Cuts|$
for their number after complete enumeration. To count the edge entries
needed to list these sets, sum their sizes: $L=\sum_{D\in\Cuts}|D|$.
For instance, the cut displayed above contributes one to $\sigma$ and
five to $L$.

Table~\ref{tab:notation} summarizes the main notation used throughout the paper.

\begin{table}[htbp]
\centering
\caption{Main notation used in the paper.}
\label{tab:notation}
\small
\begin{tabular}{>{\raggedright\arraybackslash}p{0.20\linewidth}
                >{\raggedright\arraybackslash}p{0.70\linewidth}}
\toprule
Symbol & Meaning \\
\midrule
$G=(V,E)$ & connected undirected input graph with vertex set $V$ and edge set $E$ \\
$s,t$ & source and sink vertices, respectively \\
$n,m$ & numbers of vertices and edges, respectively \\
$U,W$ & arbitrary subsets of $V$ \\
$\overline U$ & complement $V\setminus U$ \\
$E(U,W)$ & edges with one endpoint in $U$ and the other in $W$ \\
$E(U)$ & edges whose two endpoints belong to $U$ \\
$G[U]$ & subgraph of $G$ induced by $U$ \\
$\delta(U)$ & edge boundary $E(U,\overline U)$ \\
$S,T$ & current source and sink shores, where $T=V\setminus S$ \\
$C$ & edge set of the current cut, determined by $S$ as $C=\delta(S)$ \\
$F$ & canonical forbidden set \\
$X$ & search state $(S,T,C,F)$ \\
$\prec$ & fixed total order used for canonical branching \\
$\bnd(S,T)$ & vertices of $T$ adjacent to at least one vertex of $S$ \\
$\AP(T)$ & articulation vertices of $G[T]$ \\
$U(X)$ & unordered candidates not excluded by $F$ or by the sink $t$ \\
$Q(X)$ & feasible extension vertices at state $X$ \\
$Q_\theta(X)$ & feasible extension vertices computed by the Hybrid oracle \\
$\Cuts$ & family of cuts reported by an algorithm \\
$\theta$ & switching threshold of the Hybrid algorithm \\
$\sigma$ & number of minimal $s$--$t$ cuts, $|\Cuts|$ \\
$L$ & total explicit output size, $\sum_{D\in\Cuts}|D|$ \\
\bottomrule
\end{tabular}
\end{table}

The algorithms are applied to the two-terminal relevant core of the network.
Thus, we make the following assumptions.

\begin{itemize}
\item[(A1)] $G$ is a finite, connected, undirected graph without loops. Parallel edges, if present, are treated as distinct elements of $E$.
\item[(A2)] The terminals $s$ and $t$ are distinct.
\item[(A3)] Every vertex and edge retained in $G$ belongs to at least one simple
$s$--$t$ path.
\end{itemize}

\paragraph{Obtaining the two-terminal core.}
Compute the blocks and articulation vertices by depth-first search
\citep{tarjan1972dfs}, treating each bridge as a block. In the block--cut
tree, represent a terminal by its articulation vertex if it is one,
and otherwise by its unique block. Retain the vertices and edges of
the blocks on the tree route between the terminal representatives,
including the endpoint blocks when the representatives are blocks.
When both terminals are represented by the same block, retain that block.

A simple $s$--$t$ path cannot enter a block off this route: to return
to the route it would have to revisit the same articulation vertex.
Conversely, each route block has distinct entry and exit vertices,
given by the successive articulation vertices or by the terminals.
In a biconnected block every edge lies on a simple path between these
two vertices: add an auxiliary edge between them and use the fact
that two edges in a biconnected graph lie on a common cycle, then
remove the auxiliary edge. This fact also covers parallel edges,
allowing a two-edge cycle; for a bridge block the statement is immediate.
The paths within successive blocks concatenate without repeating vertices,
since the blocks meet only at the successive articulation vertices.
The reduction therefore keeps an edge or vertex precisely when it lies
on a simple $s$--$t$ path. Constructing the tree, tracing the route,
and collecting the retained edges take linear time and space in the
input size.

An edge set disconnects the terminals exactly when it meets every
simple $s$--$t$ path. Since preprocessing leaves this path family
unchanged, its inclusion-minimal hitting sets, and hence the minimal
$s$--$t$ edge cuts, are unchanged as sets of original edge identifiers.

In particular, (A3) implies that $G[V\setminus\{s\}]$ is connected: for any
vertex $v\ne s$, the part from $v$ to $t$ of a simple $s$--$t$ path containing
$v$ avoids $s$.

The following characterization is well known and is the basis of the
enumeration.

\begin{lemma}[Connected-shore characterization]
\label{lem:connected-shores}
Let $U\subset V$, $s\in U$, and $t\notin U$. Then $\delta(U)$ is a minimal
$s$--$t$ cut if and only if both $G[U]$ and $G[\overline U]$ are connected.
\end{lemma}

\begin{proof}
Suppose that the two induced subgraphs are connected. Removing $\delta(U)$
disconnects $s$ from $t$. If any edge $uv\in\delta(U)$ is restored, one can
go from $s$ to $u$ inside $G[U]$, use $uv$, and then go from $v$ to $t$
inside $G[\overline U]$. Thus, every edge of the cut is necessary.

Conversely, suppose that $\delta(U)$ is minimal. If $G[U]$ is disconnected,
let $U_s$ be its component containing $s$. Then $\delta(U_s)$ is an
$s$--$t$ cut properly contained in $\delta(U)$, which is a contradiction.
The same argument applied to the component of $G[\overline U]$ containing
$t$ proves that the sink shore is connected.
\end{proof}

\begin{lemma}[Simultaneous feasibility test]
\label{lem:simultaneous}
Assume that $G[S]$ and $G[T]$ are connected. For
$v\in T\setminus\{t\}$, the two graphs $G[S\cup\{v\}]$ and
$G[T\setminus\{v\}]$ are connected if and only if
\[
 v\in\bnd(S,T)\setminus\AP(T).
\]
\end{lemma}

\begin{proof}
The graph $G[S\cup\{v\}]$ is connected exactly when $v$ has a neighbor in
$S$, which gives the boundary condition. Since $G[T]$ is connected,
$G[T\setminus\{v\}]$ remains connected exactly when $v$ is not an
articulation vertex of $G[T]$.
\end{proof}

\section{The enumeration algorithms}
\label{sec:algorithms}

We first describe the part of the 2020 algorithm that is relevant to the
present work. Then ABA and the Hybrid algorithm are presented. In the common traversal analyzed below, the three
methods use the same fixed total order $\prec$ on $V\setminus\{s,t\}$ and
the same incremental update of the current cut.

\subsection{The 2020 candidate-by-candidate algorithm}

The algorithm proposed in \citet{forghani2020allmc} starts with
$S=\{s\}$ and $T=V\setminus\{s\}$. To decide whether to extend $S$, it takes
a neighbor $v\in T\setminus\{t\}$ of $S$ and checks the connectivity of
$G[T\setminus\{v\}]$. A successful test moves $v$ to $S$, reports the
resulting cut, and takes the search one level deeper. A failed test rules out
that move at the current level only, and the algorithm tries another
candidate. When the search returns from a child, a depth-dependent exclusion
set prevents a
previously completed sibling from being generated again. For the full
iterative procedure and a worked example, see the original paper.

When several boundary vertices are eligible for testing, the 2020 procedure
traverses much of the same subgraph after each tentative deletion. ABA
classifies these vertices in one pass. We compare the tests within the
same traversal: both use the state, order, and child rule below. Both
consider exactly the vertices in $U(X)$ and keep the accepted ones in
order. A child inherits earlier accepted siblings as exclusions, but not
vertices that failed the test. By Lemma~\ref{lem:simultaneous}, the two
tests produce the same ordered list, so they build the same children at
every state. The order in which the original iterative algorithm reports
its cuts need not match the order of this common traversal.

\subsection{Articulation-based algorithm}
\label{subsec:aba}

ABA keeps four pieces of information at each state:
\begin{equation}
 X=(S,T,C,F),
 \label{eq:state}
\end{equation}
Both shores, $S$ and $T$, are connected, and $C=\delta(S)$ is the current
cut. The forbidden set $F\subseteq T$ assigns each possible shore to one
branch; it does not test whether a move preserves connectivity.

The candidates at $X$ are the boundary vertices left after excluding $t$
and the vertices forbidden by the canonical rule:
\begin{equation}
 U(X)=\bnd(S,T)\setminus(F\cup\{t\}).
 \label{eq:raw-candidates}
\end{equation}
By Lemma~\ref{lem:simultaneous}, all the feasible extensions are obtained
simultaneously as
\begin{equation}
 Q(X)=U(X)\setminus\AP(T).
 \label{eq:aba-feasible}
\end{equation}
Suppose that $Q(X)=(v_1,\ldots,v_q)$ according to the fixed order $\prec$.
The canonical rule for the child reached through $v_j$ is to forbid all
earlier feasible candidates, $v_1,\ldots,v_{j-1}$, in addition to those
already forbidden.

Moving $v$ across the boundary changes cut membership only for edges incident
with $v$. Add its edges to the remaining sink shore and remove its edges
to the old source shore:
\begin{equation}
 \delta(S\cup\{v\})=
 \bigl(C\cup E(\{v\},T\setminus\{v\})\bigr)
 \setminus E(\{v\},S).
 \label{eq:cut-update}
\end{equation}
In a bit vector, this amounts to taking the exclusive-or of the current
cut vector with the incidence vector of $v$.

\begin{algorithmblock}{ABA: articulation-based enumeration}
\label{alg:aba}
\textbf{Input:} Terminals $s,t$, a fixed vertex order $\prec$, and the
preprocessed core $G=(V,E)$ satisfying (A1)--(A3).

\textbf{Output:} Every minimal $s$--$t$ cut.

\smallskip
Start at $X_0=(\{s\},V\setminus\{s\},\delta(\{s\}),\varnothing)$.
Emit $\delta(\{s\})$, then call \textsc{ABA-Search}$(X_0)$.

\smallskip
\textsc{ABA-Search}$(X=(S,T,C,F))$:
\begin{enumerate}
\item Compute $\AP(T)$ by one depth-first search of $G[T]$.
\item Form the ordered set
$Q(X)=\bnd(S,T)\setminus(F\cup\AP(T)\cup\{t\})
=(v_1,\ldots,v_q)$.
\item For $j=1,\ldots,q$, do:
  \begin{enumerate}
  \item $S_j\leftarrow S\cup\{v_j\}$ and
        $T_j\leftarrow T\setminus\{v_j\}$;
  \item update $C_j=\delta(S_j)$ by \eqref{eq:cut-update};
  \item $F_j\leftarrow F\cup\{v_i:1\le i<j\}$;
  \item Emit $C_j$, then recurse by calling
        \textsc{ABA-Search}$(S_j,T_j,C_j,F_j)$.
  \end{enumerate}
\item Return when the loop over the children ends.
\end{enumerate}
\end{algorithmblock}

Emitting a cut need not mean keeping it in memory. The implementation can
store the cut, write it to a file, or use it only to update a count and an
order-independent fingerprint. The search visits the same states in all
three cases.

\subsection{Hybrid algorithm}
\label{subsec:hybrid}

One articulation search can save work when there are several candidates
to test. With only one vertex in $U(X)$, a direct connectivity test may
cost less than computing the low-link values for the whole sink shore.
Accordingly, the Hybrid algorithm changes Step 1 of ABA as follows:
\begin{equation}
 Q_{\theta}(X)=
 \begin{cases}
 \{v\in U(X):G[T\setminus\{v\}]\text{ is connected}\},
     & |U(X)|<\theta,\\[2mm]
 U(X)\setminus\AP(T), & |U(X)|\ge\theta.
 \end{cases}
 \label{eq:hybrid-oracle}
\end{equation}
All the remaining steps, including the canonical forbidden set and the cut
update, are exactly the same as in Algorithm~\ref{alg:aba}. Thus, the Hybrid
method is not a switch between two complete enumeration algorithms. It is one
canonical enumeration algorithm with two equivalent feasibility oracles.

The threshold $\theta$ is an implementation parameter rather than a graph
property. In the experiments of this paper it is fixed at $\theta=2$.
Consequently, a state with zero or one unexcluded candidate uses an individual
connectivity test, whereas a state with at least two candidates uses the
articulation-based classification. The calibration leading to this choice is
given in Section~\ref{subsec:theta}.

\subsection{Illustration of the first search states}

For the network of Fig.~\ref{fig:benchmark}, the algorithm starts from
\[
 S_0=\{s\},\quad T_0=\{1,2,3,4,t\},\quad
 C_0=\{e_{s1},e_{s2}\}.
\]
There is no articulation vertex in $G[T_0]$, and
$\bnd(S_0,T_0)=\{1,2\}$. Thus, with the order
$1\prec2\prec3\prec4$, the two first-level children are generated by vertices 1
and 2. In the first child,
\[
 S_1=\{s,1\},\qquad
 C_1=\{e_{s2},e_{12},e_{14}\}.
\]
The boundary is now $\{2,4\}$ and again neither vertex is an articulation
vertex of the sink shore. If the branch generated by 2 is completed first,
the sibling generated by 4 inherits vertex 2 in its forbidden set. This leads
to the state illustrated in Section~\ref{sec:prelim}, for which the
remaining two boundary vertices are rejected for two different reasons. The
process continues until all nine minimal $s$--$t$ cuts of this network are
emitted.

\section{Correctness and complexity results}
\label{sec:correctness}

We first show that the source shore can be extended toward any larger
admissible source shore.

\begin{lemma}[Extension property]
\label{lem:extension}
Let $S\subset U\subset V$, where $s\in S$, $t\notin U$, and the four graphs
$G[S]$, $G[V\setminus S]$, $G[U]$, and $G[V\setminus U]$ are connected.
Under Assumption (A3), there exists a vertex $v\in U\setminus S$ such that
\[
 v\in\bnd(S,V\setminus S)
 \quad\text{and}\quad
 v\notin\AP(V\setminus S).
\]
\end{lemma}

\begin{proof}
Write $T=V\setminus S$, $A=U\setminus S$, and $B=V\setminus U$.
The set $B$ contains $t$ and induces a connected subgraph of $G[T]$.
If no articulation vertex of $G[T]$ belongs to $A$, an edge from $S$ to
$A$ exists by connectivity of $G[U]$, and its endpoint in $A$ is feasible.

Otherwise, deleting an articulation vertex in $A$ leaves all of $B$
in one component and at least one component disjoint from $B$.
Consider every way to delete one vertex of $G[T]$ and collect the resulting
components that do not meet $B$. Let $D$ be the vertex set of a smallest
such component and $c$ the vertex whose deletion produces it.
Then $D\subseteq A$, and every edge in $G[T]$ from
$D$ to its complement ends at $c$. The graph induced by $T\setminus D$
is connected: it consists of $c$ and the other components of $G[T]-c$,
each adjacent to $c$. If any $x\in D$ were an articulation vertex of
$G[T]$, a component of $G[T]-x$ not containing $c$ would therefore lie
in $D\setminus\{x\}$. This contradicts the choice of $D$.

By (A3), a simple $s$--$t$ path passes through a vertex of $D$. Both
terminals lie outside $D$. If no edge joined $D$ to $S$, such a path
would have to enter and leave $D$ through $c$, visiting $c$ twice.
Hence some vertex of $D$ is adjacent to $S$. It is not an articulation
vertex of $G[T]$, as required.
\end{proof}

\begin{proposition}[Soundness]
\label{prop:soundness}
Every cut emitted by ABA is a minimal $s$--$t$ cut.
\end{proposition}

\begin{proof}
The initial shores are connected by Assumption (A3), as noted in
Section~\ref{sec:prelim}. For the induction step, take a state in which
both $S$ and $T$ are connected. The selection rule places each chosen
vertex in $\bnd(S,T)$ but outside $\AP(T)$. Lemma~\ref{lem:simultaneous} shows that the two child
shores are connected. Equation~\eqref{eq:cut-update} gives exactly the edge
boundary of the child source shore. Its cut is therefore minimal by
Lemma~\ref{lem:connected-shores}.
\end{proof}

\begin{theorem}[Completeness and uniqueness]
\label{thm:aba-correct}
ABA enumerates every minimal $s$--$t$ cut exactly once.
\end{theorem}

\begin{proof}
Let $\delta(U)$ be any minimal $s$--$t$ cut and take $U$ as its source
shore. Starting at the root, follow a branch that keeps $S\subseteq U$ and
$F\cap(U\setminus S)=\varnothing$. Both conditions hold initially. If
$S\ne U$, Lemma~\ref{lem:extension} supplies a boundary vertex in
$U\setminus S$ that is not an articulation vertex of $G[T]$. It cannot be
$t$, and the second condition keeps it out of $F$. Thus $Q(X)$ contains
at least one vertex of $U\setminus S$; let $v_j$ be the first. Each
earlier vertex in $Q(X)$ is outside $U$, since it is outside $S$ and
otherwise would have been chosen before $v_j$. Adding those earlier
vertices to the forbidden set therefore preserves the two conditions
after $v_j$ enters $S$. Each such step moves one vertex of $U\setminus S$
into $S$. The branch reaches $U$ and emits $\delta(U)$, proving completeness.

To check uniqueness, take the first state $X$ at which two search paths separate.
Let one choose $v_i$ and the other choose $v_j$, with $i<j$. The forbidden
set of the $v_j$-subtree contains $v_i$. Forbidden sets only grow
along a branch, and a forbidden vertex cannot be transferred to $S$.
Every shore in the $v_i$-subtree, by contrast, contains $v_i$.
The presence of $v_i$ therefore distinguishes the shores in the two
subtrees. Along a single branch, an ancestor and a descendant have
different shores as well, since each move enlarges
$S$. Finally, deleting $\delta(S)$ leaves $S$ as the component containing
$s$, since $G[S]$ is connected. Distinct shores therefore give distinct cuts.
\end{proof}

\begin{theorem}[Correctness of the Hybrid algorithm]
\label{thm:hybrid-correct}
For every integer $\theta\ge1$, the Hybrid algorithm enumerates the same
minimal $s$--$t$ cuts as ABA, each exactly once.
\end{theorem}

\begin{proof}
If $|U(X)|<\theta$, the first case of \eqref{eq:hybrid-oracle} accepts a
vertex exactly when deleting it keeps $G[T]$ connected. By the definition of
an articulation vertex, this set is $U(X)\setminus\AP(T)$, which is also the
set obtained by ABA. The second case uses that set directly. Hence, the two
algorithms form the same feasible set at every state and differ only in the
operation used to compute it. The result follows from
Theorem~\ref{thm:aba-correct}.
\end{proof}

\subsection{Time and memory requirements}

Let $\sigma$ be the number of minimal $s$--$t$ cuts.
Theorem~\ref{thm:aba-correct} gives a one-to-one correspondence between
the cuts and the search states: each state, including the root, emits
one cut. We measure enumeration work on the preprocessed graph. At one ABA state, the
articulation vertices of $G[T]$ are computed in
\[
 \Oh\bigl(|T|+|E(T)|\bigr)
\]
time by a depth-first search with discovery and low-link values
\citep{tarjan1972dfs}. One can collect the boundary and the feasible
vertices in that traversal or use boundary flags maintained by the search.
Since a
connected graph has $m\ge n-1$, the total classification time is
$\Oh(m\sigma)$.

For explicit edge-list output, the total number of edge entries is
\begin{equation}
 L=\sum_{C\in\Cuts}|C|.
 \label{eq:output-size}
\end{equation}
No cut can contribute more than $m$ entries, so $L\le m\sigma$. Writing the edge
lists requires $\Omega(L)$ time because every edge entry must be written.
For the upper bound, the current cut can be written in $\Oh(m)$ time by
scanning its edge-membership array and emitting the marked edge identifiers.
Forming each state also takes $\Oh(m)$ time, as detailed below.
Thus the search and explicit output together give ABA the output-sensitive
time bound
\begin{equation}
 \Oh(m\sigma).
 \label{eq:aba-complexity}
\end{equation}

For the Hybrid algorithm, a state with fewer than $\theta$ candidates uses
at most $\theta-1$ connectivity tests; every other state uses one
articulation search. Each test or search takes at most $\Oh(m)$ time, and
state maintenance and output are unchanged. The total time bound is
\begin{equation}
 \Oh(\theta m\sigma).
 \label{eq:hybrid-complexity}
\end{equation}
When $\theta$ is a fixed constant, as it is in this work, this reduces to
the ABA bound $\Oh(m\sigma)$.

In the 2020 algorithm, as many as $n$ candidates can be tested separately at
one state. Counting both successful and unsuccessful tests, the work per
state is $\Oh(nm)$, including state formation and output. The resulting
worst-case bound is
\begin{equation}
 \Oh(nm\sigma).
 \label{eq:2020-complexity}
\end{equation}
The bound is for the traversal in Section~\ref{sec:algorithms} that
starts a separate connectivity search for each candidate it tests.

\paragraph{State maintenance and delay.}
Store edge identifiers in the adjacency lists and keep membership arrays
for the shores, the forbidden set, and the current cut. A traversal of
$G[T]$ can read the original adjacency lists and skip neighbors outside
$T$; it takes $\Oh(n+m)$ time without building the induced graph.
An edge scan can mark the boundary flags. A subsequent scan of the vertex
array collects the feasible vertices in the fixed order.

Use a reusable frame at each search depth for the state, the ordered list
of children, and the index of the next child. The depth-first searches
share one set of scratch arrays. To form a child, copy $\Oh(n+m)$ entries,
mark its earlier feasible siblings in $\Oh(n)$ time, and scan the moved
vertex's adjacency list to update the cut. Each nonroot state is formed
once, so all child construction costs $\Oh(m\sigma)$. The parent frame
remains intact while its child is explored, so returning requires no
scan to undo these changes.

After emitting a cut and before emitting the next, ABA classifies at
most one state (the one just emitted), discards at most $n$ exhausted
frames by checking their saved indices, and builds at most one child.
Thus the delay is $\Oh(n+m)$, including writing
a cut. The same argument gives $\Oh(\theta m)$ delay for Hybrid.
The working space of this frame-based implementation is
$\Oh(n(n+m))$, excluding the output. Saving all explicit cuts additionally
uses $\Theta(L)$ space. These bounds describe the stated representation;
count-only output needs no cut archive. A fingerprint evaluated by scanning
a cut costs up to $\Oh(m)$ per output; an incremental fingerprint instead
requires an update rule compatible with the edge changes in
\eqref{eq:cut-update}.

\section{Computational experiments}
\label{sec:experiments}

The timing experiments have two purposes. The first is to check that the three
implementations enumerate the same cuts. The second is to investigate when
the simultaneous articulation-based test compensates for its additional
setup cost. All three implementations use the same graph representation,
vertex order, preprocessing, cut update, and output policy. The final
comparison was run sequentially on an ASUS Zenbook S 14 with an Intel Core
Ultra 7 258V processor (2.20 GHz), 32 GB of RAM, and 64-bit Windows 11 Home
(26H2, build 26300.10075). The code was compiled with MSYS2 GCC 16.2.0 in
C++17 mode with \texttt{-O3} optimization.

Each completed run returns a cut count and three order-independent
fingerprints. The implementation scans the edges of each cut, derives
three 64-bit hash values, and updates the exclusive-or, sum, and sum of
squares accumulators, respectively. Equal counts and fingerprints provide
an implementation check without requiring the cuts to be stored.

The algorithms are referred to as 2020, ABA, and Hybrid-2. The last name
denotes the Hybrid algorithm with the threshold fixed at $\theta=2$. For
each instance we scheduled three runs per method, rotating the execution
order across repetitions. The elapsed time covers the enumeration call,
including the count and fingerprint updates, but excludes process startup,
input reading, preprocessing, and writing the result. A separate
7,200-second wall-clock limit and an 8~GiB memory limit apply to each worker
process. After a timeout, later repetitions of that method on that instance
are skipped and recorded as such; the other methods continue.

For a method that completes all three repetitions, we use the median of
the three elapsed times. Speedups over the 2020 method are calculated
instance by instance, using $T_{\text{2020}}/T_A$ for $A$ equal to ABA or
Hybrid-2, and summarized by their geometric mean. Only instances with
complete triplicates for all methods being compared enter a paired
comparison. We report noncompletions separately rather than using the
time limit as a substitute for a measured runtime.

\subsection{Selection of the Hybrid threshold}
\label{subsec:theta}

The threshold was selected before examining the final evaluation collection.
The calibration was conducted separately from the final runs. Its logs
record cut counts but not fingerprints, and its timings are used only to
compare threshold values within that experiment.
An initial screening considered $\theta=2,\ldots,10$ on 240 connected
$G(n,m)$ graphs with $n\in\{12,16,20,24\}$ and average degrees 4, 6, and 8.
Among the 236 graphs having complete paired results, $\theta=2$ was fastest
on 199 and was within 2\% of the best time on 211. Its total time was
463.992 s, compared with 488.869 s for $\theta=3$ and 508.057 s for
$\theta=4$.

A second experiment included $\theta=1$. On 69 complete graphs,
$\theta=2$ was fastest on 64 and within 2\% of the best on 67. The operation
counts explained the tradeoff. Threshold 1 made approximately 117.3 million
articulation calls and almost no individual connectivity tests, whereas
threshold 2 reduced the articulation calls to 59.6 million and introduced
approximately 57.7 million connectivity tests.

Finally, a focused calibration compared $\theta\in\{1,2,3\}$ on 18 complete
instances with $n=28$ and six available instances with $n=30$. The results
are summarized in Table~\ref{tab:theta}. All three values returned the same
cut counts on each of the 24 instances. Threshold 2 attained the lowest total time, was
fastest on 15 of the 24 instances, and was within 2\% of the best time on 18.
We therefore fixed $\theta=2$. This is an empirically selected default, not a
claim that the value is theoretically optimal or fastest on every graph.

\begin{table}[t]
\centering
\caption{Focused calibration of the Hybrid threshold on 24 instances.}
\label{tab:theta}
\begin{tabular}{rrrr}
\toprule
$\theta$ & Total time (s) & Fastest instances & Within 2\% of best \\
\midrule
1 & 16,143.089 & 5 & 11 \\
\textbf{2} & \textbf{13,647.654} & \textbf{15} & \textbf{18} \\
3 & 15,012.383 & 4 & 4 \\
\bottomrule
\end{tabular}
\end{table}

\subsection{Random-network experiments}
\label{subsec:random-results}

The random benchmark contains 192 connected graphs from
four models: Barab\'asi--Albert (BA), Erd\H{o}s--R\'enyi $G(n,m)$ (ER),
random regular (RR), and Watts--Strogatz (WS). We used the same 16
settings for each model: four input sizes ($n=14,18,22,26$) crossed
with four target average degrees (4, 6, 8, and 10). We generated three
independent graphs per setting, for a total of 48 per model. In each
input file the source is vertex 0 and the sink is vertex $n-1$. Before
timing begins, the loader prunes degree-one nonterminals until none
remain, then keeps the blocks on the route between the terminals in
the block-cut tree (Section~\ref{sec:prelim}). Renumbering keeps both
original terminals. We retain the
original graph files, so the dimensions in the timing records may differ
from those in the generation manifests. The same preprocessing is applied
to the SNDlib instances, and all three methods receive the same reduced
graph for a given terminal pair.

All 1,728 runs completed: three repetitions for each algorithm on each
instance. For a given graph, every repetition of every algorithm
returned the same cut count and fingerprints.
As shown in Table~\ref{tab:random}, ABA and Hybrid-2 were faster than the
2020 method on 162 and 175 instances, respectively. Their geometric-mean
speedups were 1.128 and 1.145, and both methods improved on the baseline
in all four families by this measure. The largest gains occurred on the
BA graphs, where the geometric-mean speedups of ABA and Hybrid-2 were
nearly the same.

\begin{table}[t]
\centering
\caption{Results on the 192 instances in the four-model collection. Speedups are
geometric means of paired ratios formed from the per-instance median times.}
\label{tab:random}
\begin{tabular}{lrrrrr}
\toprule
 & & \multicolumn{2}{c}{Speedup over 2020} & \multicolumn{2}{c}{Faster than 2020} \\
\cmidrule(lr){3-4}\cmidrule(lr){5-6}
Family & Instances & ABA & Hybrid-2 & ABA & Hybrid-2 \\
\midrule
BA & 48 & 1.197 & 1.196 & 45 & 43 \\
ER & 48 & 1.115 & 1.142 & 44 & 46 \\
RR & 48 & 1.069 & 1.103 & 36 & 45 \\
WS & 48 & 1.132 & 1.143 & 37 & 41 \\
\midrule
All & 192 & 1.128 & 1.145 & 162 & 175 \\
\bottomrule
\end{tabular}
\end{table}

\begin{figure}[t]
\centering
\includegraphics[width=.78\linewidth]{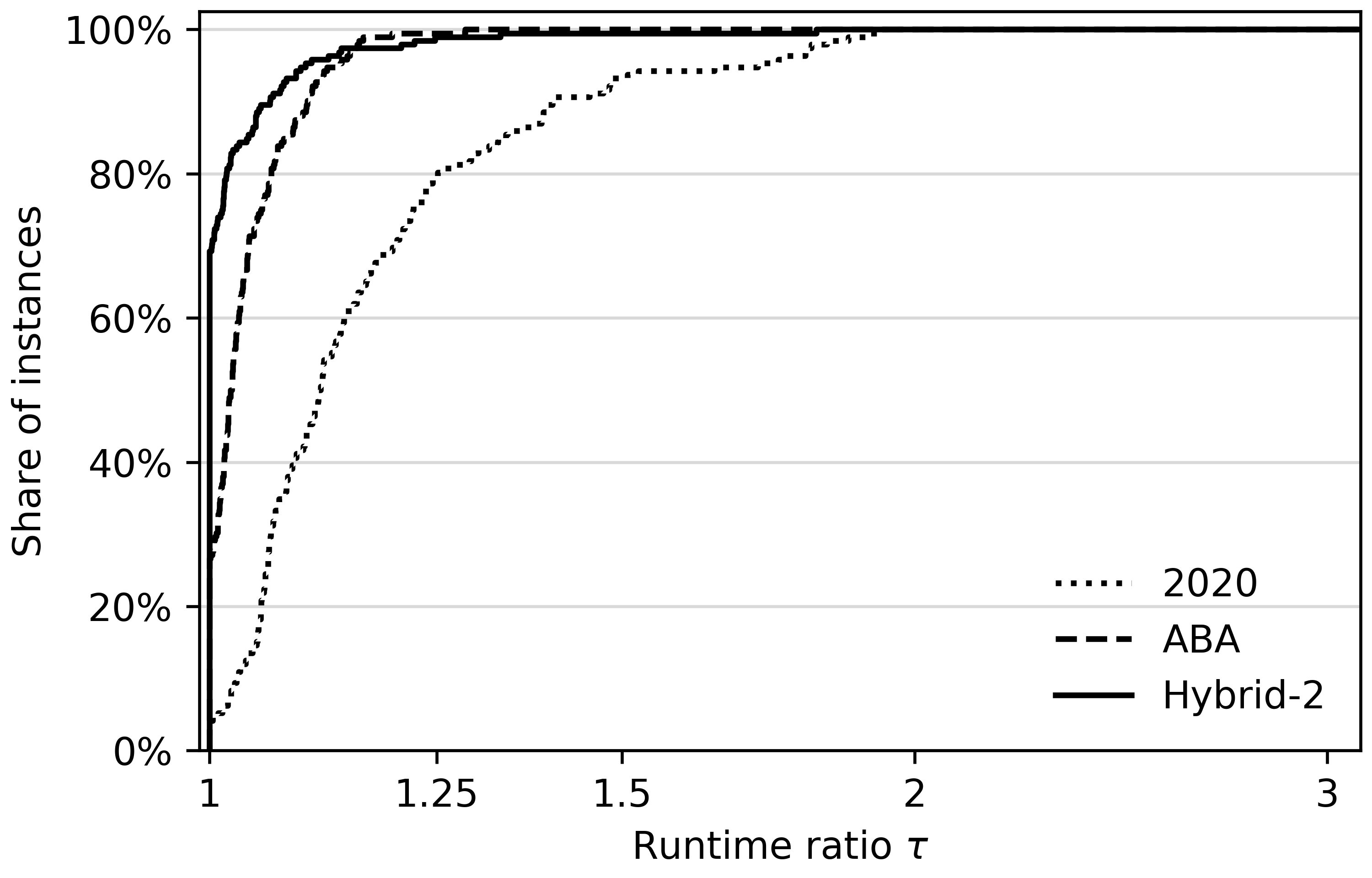}
\caption{Dolan--Mor\'e performance profiles on the 192 random-network
instances. Runtime ratios are shown on a logarithmic scale.}
\label{fig:random-performance-profile}
\end{figure}

Figure~\ref{fig:random-performance-profile} compares the three algorithms
using the performance profile of Dolan and Mor\'e \citep{dolan2002profiles}.
For each instance, we divide each algorithm's median elapsed time by the
smallest of the three median times. At $\tau\geq 1$, each curve gives the
fraction of instances with a ratio no greater than $\tau$. In particular,
the value at $\tau=1$ counts the instances on which the algorithm was
fastest, including ties.

Hybrid-2 was fastest on 133 of the 192 instances (69.3\%), compared with
51 for ABA and eight for 2020. It was within 10\% of the fastest median
time on 183 instances (95.3\%), compared with 172 (89.6\%) for ABA and
85 (44.3\%) for 2020. All three methods were within a factor of two of
the fastest time on every random instance. In this collection, the main
benefit of the Hybrid rule is therefore that it more often finishes first
or close to first, rather than that it makes large gains on individual cases.

\subsection{SNDlib topologies}
\label{subsec:sndlib-results}

Random graphs provide controlled variation but cannot represent all the
structures encountered in communication networks. We therefore constructed a
second collection from six SNDlib physical topologies
\citep{orlowski2010sndlib}. The frozen topology files were obtained from
TopoHub 1.5.1 \citep{jurkiewicz2023topohub}. Capacities, costs, geographical
lengths, and traffic demands were ignored because the enumeration algorithms
use only the undirected graph.

Six terminal pairs were selected for every topology before any enumeration
time or cut count was observed. The rules pick one diameter pair and
three distant pairs with different degree combinations: low--low,
high--high, and high--low. The remaining choices are two adjacent
high-degree vertices and a pair near the medians for distance and
degree sum. The original SNDlib identifiers break ties. After selection,
we label the two terminals 0 and $n-1$. The 36 instances thus range
from peripheral to hub and mixed pairs, and from nearby to distant
pairs, with a typical pair included for each topology.

Table~\ref{tab:sndlib} compares completion counts and speedups. All
three methods completed every repetition on 30 instances. On those
instances, each proposed method beat the 2020 method 29 times; the
geometric-mean speedups were 1.897 for ABA and 1.911 for Hybrid-2.
COST266 and Germany50 showed the largest topology-level gains:
both methods were about 2.7 times as fast on COST266 and 2.8 times
as fast on Germany50. For each instance, the completed runs gave
identical cut counts and fingerprints.

\begin{table}[t]
\centering
\caption{Completion counts and paired speedups on SNDlib. Topology
dimensions are given before preprocessing. Completion counts require
all three repetitions of a method; geometric means use only instances
completed by all three methods. Each topology has six instances.}
\label{tab:sndlib}
\small
\begin{tabular}{lrrrrrrr}
\toprule
 & & & \multicolumn{3}{c}{Instances completed} & \multicolumn{2}{c}{Speedup over 2020} \\
\cmidrule(lr){4-6}\cmidrule(lr){7-8}
Topology & $n$ & $m$ & 2020 & ABA & Hybrid-2 & ABA & Hybrid-2 \\
\midrule
Nobel-Germany & 17 & 26 & 6 & 6 & 6 & 1.238 & 1.210 \\
GEANT & 22 & 36 & 6 & 6 & 6 & 1.431 & 1.614 \\
Nobel-EU & 28 & 41 & 6 & 6 & 6 & 1.830 & 1.742 \\
COST266 & 37 & 57 & 6 & 6 & 6 & 2.706 & 2.662 \\
Germany50 & 50 & 88 & 6 & 6 & 6 & 2.802 & 2.814 \\
TA2 & 65 & 108 & 0 & 6 & 6 & -- & -- \\
\midrule
All & & & 30 & 36 & 36 & 1.897 & 1.911 \\
\bottomrule
\end{tabular}
\end{table}

TA2 separates the two articulation-based methods from the 2020 method
more clearly. ABA and Hybrid-2 completed every repetition for all six
terminal pairs, with median times ranging from about 49 to 93 minutes.
The 2020 method timed out on its first repetition for each pair; its
remaining two repetitions per pair were skipped. None of these six
instances enters the speedup calculation against the baseline. Over all 36
SNDlib instances, ABA and Hybrid-2 were close: the geometric mean of the
ABA-to-Hybrid-2 time ratios was 1.005, and Hybrid-2 was faster on 16 instances.

\subsection{Connectivity-based vulnerability: the GEANT topology}
\label{subsec:geant-case}

The timings show how quickly the algorithms generate the cuts. We now use
the cuts themselves to address a planning question: if one link can be
protected, how does that choice change the outages that disconnect a
specified pair? We use the archived SNDlib instance
\texttt{SND\_geant\_p03}, with 22 vertices and 36 links. The source and sink
are vertices 0 and 21 in the archived labelling. This is the distant pair
with high-degree terminals selected by the benchmark rule in
Section~\ref{subsec:sndlib-results}.

In the model, a link is either available or failed, and a protected link
is assumed to remain available. We consider connectivity only: a pair is
connected if at least one path survives, irrespective of its capacity or
routing cost. Let $E_{\mathrm{p}}$ be the set of protected links, and let
$Z$ be a set of failed links disjoint from $E_{\mathrm{p}}$. The terminals
are disconnected if and only if $Z$ contains at least one minimal cut.
Thus the number of distinct disconnecting scenarios with exactly $k$
failed links is
\begin{equation}
 N_k(E_{\mathrm{p}})=\left|\left\{Z\subseteq E\setminus E_{\mathrm{p}}:
 |Z|=k,\ \exists C\in\Cuts\text{ with }C\subseteq Z\right\}\right|.
 \label{eq:geant-outage-count}
\end{equation}
To compute this count, we enumerate the minimal cuts once and keep the
edge lists. For each protection option, we disregard cuts containing a
protected link and extend the remaining cuts of size at most $k$ to
$k$-link failure sets using unprotected links. A failure set containing
more than one cut is counted only once. Changing the protection option
does not require a new call to the enumeration algorithm. The computations
in this example are separate from the count-and-fingerprint timing runs.

There are 5,508 minimal cuts for the selected pair, four of which have
minimum size five. Exactly three links, denoted by $e_1$, $e_2$, and $e_3$,
occur in all four smallest cuts. They are the first three links listed
after the dimension line in the archived graph file. Protecting any one
of them raises the minimum cut size to six. Protecting any other single
link leaves at least one size-five cut.

\begin{table}[htbp]
\centering
\caption{Minimum cut size and distinct disconnecting scenarios with exactly
$k$ failed links for the GEANT terminal pair.}
\label{tab:geant-protection}
\small
\begin{tabular}{lrrrr}
\toprule
Protected links & Minimum cut size & $k=5$ & $k=6$ & $k=7$ \\
\midrule
None          & 5 & 4 & 140 & 2331 \\
$\{e_1\}$     & 6 & 0 &  12 &  360 \\
$\{e_2\}$     & 6 & 0 &   8 &  240 \\
$\{e_3\}$     & 6 & 0 &  16 &  464 \\
\bottomrule
\end{tabular}
\end{table}

\begin{samepage}
The minimum cut size alone cannot distinguish these three options.
Table~\ref{tab:geant-protection} shows that protecting $e_2$ leaves the
fewest disconnecting scenarios of sizes six and seven. In particular,
eight six-link outages still disconnect the pair under this option,
compared with sixteen when $e_3$ is protected. To resolve this tie, we
needed cuts larger than the original minimum, although cuts larger than
seven did not enter this particular comparison. The result is a screening
of protection options for one pair under the stated connectivity model.
The counts are not failure probabilities; link reliability, correlated
outages, traffic demand, and protection costs could change the ranking in
an operational study.\par
\end{samepage}

\subsection{Discussion}

The comparison points to two distinct effects. Using one articulation
search in place of several connectivity tests produces the larger gain,
particularly on the more demanding SNDlib instances. Switching back to
the direct test for a single candidate gives Hybrid-2 a smaller advantage
on the random suite. On SNDlib, it does not materially change the aggregate
time or the set of completed instances. Thus, the benefit of the switch
depends on the search states encountered, not simply on the size of the
input graph.

The count-and-fingerprint output policy is important in this comparison.
Saving every cut may dominate both time and memory when millions of solutions
exist, and would measure the output container as much as the search. The
selected policy still visits every cut and updates the same verification
statistics, but permits larger instances to be studied. For the GEANT case,
we requested the edge sets explicitly because the cut count alone cannot
distinguish the protection options.

\section{Concluding remarks}
\label{sec:conclusion}

The repeated connectivity test is a natural way to decide whether a boundary
vertex can be moved from the sink shore to the source shore. Its drawback is
that several closely related induced subgraphs may be traversed at the same
search state. Here, this local decision was reconsidered from the viewpoint
of articulation vertices. One depth-first search then identifies every vertex
whose deletion would disconnect the sink shore.

Using this result, ABA was proposed to enumerate all minimal $s$--$t$ cuts.
The canonical forbidden set assigns every connected source shore to one
branch, while the incremental edge update avoids reconstructing a cut after
each move. We also proposed a Hybrid algorithm. It uses a direct connectivity
test when there is only one unexcluded candidate and the articulation-based
test otherwise. The two feasibility procedures are equivalent, and therefore
the Hybrid method changes the computational work without changing the search
tree or its solutions.

The theoretical results show that ABA and the fixed-threshold Hybrid method
have output-sensitive time complexity $\Oh(m\sigma)$, where $\sigma$ is
the number of minimal cuts. The computational results help distinguish what
is gained from batching the tests from what is gained from switching between
them. On the random graphs, Hybrid-2 was more often the fastest method,
although its gain over ABA was small on average. On the SNDlib instances,
the two methods had nearly the same overall performance. Both completed
all six TA2 instances on which the 2020 method reached the time limit.
Thus, the main improvement on these instances came from the
articulation-based test itself. The Hybrid rule is a useful addition, but
its benefit depends on the search states encountered.

The GEANT example illustrates a different use of enumeration. Three
single-link protection options were equivalent if judged only by the
minimum cut size. By examining the remaining cuts, we found that the
options leave different numbers of outages that can disconnect the same
pair. A planner can use this distinction to screen alternatives before
introducing traffic requirements, link failure probabilities, or costs.
The model used here does not account for those quantities, so the ranking
applies only to the connectivity criterion and the pair examined.

There are several possible continuations of this work. Structural quantities
available during the search may support a better switching rule than a fixed
candidate threshold. Incremental maintenance of articulation information may
also reduce the work shared by parent and child states. Finally, the canonical
subtrees are independent after they are formed. This makes the proposed
sequential search a suitable basis for a separate study of parallel
enumeration, without changing the definition or the correctness of the
algorithm considered here.

\section*{Acknowledgments}
The authors thank the National Council for Scientific and Technological
Development (CNPq) under grant 303906/2025-1 for supporting this work.

\section*{Declaration of competing interest}
The authors declare that they have no known competing financial interests or
personal relationships that could have appeared to influence the work
reported in this paper.

\section*{Declaration of generative AI use}
During the preparation of this work, the authors used OpenAI's ChatGPT,
including its Codex capabilities, to assist with language editing, drafting,
and revising the manuscript. Codex also assisted with the development and
checking of computational scripts used in the experiments. The authors
reviewed and critically evaluated all AI-assisted suggestions and revisions,
independently verified the algorithms and numerical results, and take full
responsibility for the content of the published article.

\section*{Data availability}
The graph instances, their generation manifests, the implementation used in
the final experiments, the raw timing records, and reproduction instructions
are available at
\url{https://github.com/MajidForghani/min-st-cut-seq-enum}.

\bibliographystyle{unsrtnat}
\bibliography{references_sequential_mc}

\end{document}